\documentclass{iopjournal}

\usepackage[T1]{fontenc}
\usepackage{lmodern}
\usepackage{amsmath,amssymb}
\usepackage{microtype}
\usepackage[numbers,sort&compress]{natbib}

\makeatletter
\renewcommand{\section}{\@startsection{section}{1}{\z@}
  {-4ex\@plus -1ex \@minus -.2ex}
  {6pt}
  {\reset@font\normalsize\bfseries\raggedright}}
\makeatother

\newcommand{\radov}{n}
\newcommand{\radpar}{\lambda}
\newcommand{\cutfreq}[2]{\kappa_{#1#2}}
\newcommand{\cutfreqS}[2]{\kappa_{#1,#2}}
\newcommand{\radeig}[2]{\kappa_{#1#2}^{2}}

\begin{document}

\begingroup
\setlength{\hsize}{139mm}
\title{Rotating Unruh--DeWitt detectors in Melvin spacetime:
  a sharp no-click threshold from geometric confinement}
\endgroup

\begingroup
\setlength{\parindent}{0pt}
\author{\large Ricardo A. Mosna$^{1}$ and Jo\~ao P. M. Pitelli$^{2}$}

\affil{$^{1}$\,Instituto de F\'isica Gleb Wataghin,
  Universidade Estadual de Campinas, 13083-859, Campinas, S\~ao Paulo, Brazil}

\affil{$^{2}$\,Departamento de Matem\'atica Aplicada,
  Universidade Estadual de Campinas, 13083-859 Campinas, S\~ao Paulo, Brazil}

\noindent\email{$^{1}$\,\href{mailto:mosna@unicamp.br}{mosna@unicamp.br}
  \qquad $^{2}$\,\href{mailto:pitelli@unicamp.br}{pitelli@unicamp.br}}\par
\endgroup

\begingroup
\makeatletter
\renewcommand{\@makefntext}[1]{\noindent#1}
\makeatother
\renewcommand{\thefootnote}{}
\footnotetext[0]{\color[gray]{0.18}This is the Accepted Manuscript
version of an article accepted for publication in \textit{Classical and Quantum Gravity}.
IOP~Publishing~Ltd is not responsible for any errors or omissions in this version
of the manuscript or any version derived~from~it. Upon publication,
the Version of Record is available online at
\href{https://doi.org/10.1088/1361-6382/aecfd2}{10.1088/1361-6382/aecfd2}.}
\endgroup

\begin{abstract}
\setlength{\baselineskip}{13pt}
We study uniformly rotating Unruh--DeWitt detectors coupled to a massless
minimally coupled scalar field in the static vacuum of the Melvin magnetic
universe, with magnetic-field parameter $B$.  Melvin spacetime provides a globally
hyperbolic, boundaryless, and radially noncompact realization of the
rotating-detector no-click mechanism: confinement arises from the asymptotic
geometry rather than from a reflecting wall, compact spatial topology, or
boundary data at a timelike boundary.  For circular motion, the local timelike
bound $\Omega<\Omega_{\max}(\rho)$ has the minimum
$\Omega_{\rm crit}=8B/(3\sqrt3)$.  We show that the same scale controls the
nonaxisymmetric scalar spectrum.  The discrete radial eigenvalues are
$\kappa_{mn}^2$, and the corresponding positive cutoff frequencies satisfy
$\kappa_{mn}>m\Omega_{\rm crit}$, with $m=1,2,\ldots$ denoting the magnitude
of the azimuthal quantum number and $n=0,1,2,\ldots$ the radial overtone.
It follows that every positive-gap detector on a timelike
circular orbit has vanishing stationary excitation rate for
$0\leq\Omega\leq\Omega_{\rm crit}$; the critical value is included, with the
null circular orbit excluded.  The threshold is sharp: for a detector at radius
$\rho_0$, large-$m$ asymptotics show that excitation channels open whenever
$\Omega_{\rm crit}<\Omega<\Omega_{\max}(\rho_0)$.  We also compute normalized
Gaussian-switched responses as effectively finite-duration observables.  They sample the
channel-opening singularities of the ideal stationary rate with finite
frequency width and include the axisymmetric continuum absent from positive-gap
stationary excitation.  Thus
Melvin spacetime acts as a geometrical waveguide for rotating detectors, with a sharp
threshold set by the same scale that governs its eikonal normal modes.
\end{abstract}

\section{Introduction}
\label{sec:introduction}

Unruh--DeWitt detectors provide an operational way of probing a quantum field
along a prescribed worldline \cite{Unruh1976,DeWitt1979}.  Uniform circular
motion is a particularly useful case because the detector response is not fixed
by a local acceleration scale alone.  It also depends on how the field modes are
organized globally, and on whether the detector rotation can resonate with their
azimuthal dependence.

This is already visible in flat spacetime.  A positive-static-frequency mode
with angular dependence $e^{im\phi}$ is sampled along a circular orbit through
the combination $\omega-m\Omega$, where $\Omega$ is the angular velocity of
the detector.  Equivalently, the relevant time translation along the orbit is
generated by the helical Killing field $K=\partial_t+\Omega\partial_\phi$.  In
unbounded Minkowski spacetime, $K$ becomes spacelike outside the
so-called speed-of-light cylinder, and modes of positive static frequency but
negative helical frequency occur for every nonzero $\Omega$
\cite{LetawPfautsch1980,Letaw1981}.  A positive-gap detector can then excite by
coupling to these negative-helical-frequency modes; the required energy is
supplied by the external agent that maintains the prescribed rotating motion.

Confinement can remove such modes from the detector's reach.  Davies, Dray and
Manogue showed that a reflecting cylindrical wall suppresses excitation when the
wall lies inside the light cylinder, because the transverse spectrum then has a
large enough gap \cite{DaviesDrayManogue1996}.  They also gave wall-free compact
examples, including $S^2\times\mathbb R^2$ and the Einstein static universe,
where compact geometry supplies the relevant gap.  Nicolaevici later proved a
general null-response result for uniformly rotating detectors in static
axisymmetric settings under compact confinement assumptions
\cite{Nicolaevici2001}.  The common idea is simple: in each azimuthal sector one
compares the rotational frequency $m\Omega$ with the lowest field frequency
allowed by the geometry.  Related issues also arise for rotating frames in
$\mathrm{AdS}_3$ and $\mathrm{AdS}_4$ \cite{ThompsonWinstanley2025}.  There,
for sufficiently small angular velocity, no speed-of-light surface is present
and rotating detectors have vanishing response, but the spacetime has a timelike
conformal boundary at infinity, where boundary data for the field must be
specified.

The continuum response for circular motion and its translation to analogue
systems have been analysed in both $3+1$ and $2+1$ dimensions
\cite{Biermann2020}. Recent analogue-gravity proposals use localized laser
probes in circular motion, coupled to density fluctuations in Bose--Einstein
condensates \cite{Gooding2020} and to third-sound fluctuations in superfluid
helium \cite{Bunney2024}, to detect an analogue of the circular Unruh effect.
With cylindrical confinement, impurity detectors in condensates exhibit
excitation thresholds and channel-opening peaks determined by the phonon
spectrum \cite{Marino2020}. Cavity proposals also exploit mode selection and
collective enhancement to increase the observable signal \cite{Zheng2025}.
These settings illustrate how the trajectory, dispersion relation and
confinement jointly affect the response. Here, the radial cutoff frequencies
of the nonaxisymmetric modes are generated by the asymptotic spacetime
geometry, while the longitudinal momentum remains continuous.

The question addressed here is whether the same rotating-detector suppression
mechanism can occur without a reflecting wall, without compact radial topology,
and without boundary data at a timelike boundary.  The Melvin magnetic universe
is a natural setting for this question.  It is static, cylindrically symmetric,
globally hyperbolic and boundaryless, with a noncompact radial direction.  Its
scalar field is not confined in a box: the longitudinal momentum remains
continuous.  For nonzero azimuthal number, however, the asymptotic Melvin
geometry makes the radial scalar potential grow at large radius.  In this sense
Melvin spacetime acts as a geometrical waveguide: the nonaxisymmetric sectors have
discrete radial eigenvalues $\radeig{m}{\radov}$, with positive cutoff frequencies
$\cutfreq{m}{\radov}$, while propagation along the symmetry axis remains continuous.

\begin{figure}[!htbp]
  \centering
  \includegraphics[width=0.94\textwidth]{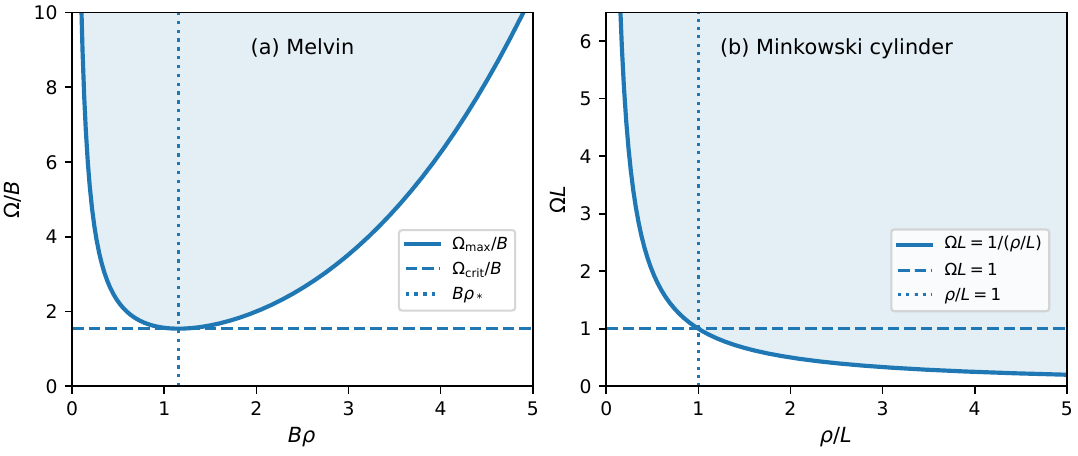}
  \caption{Local timelike bounds for rigid rotation.  Left: Melvin spacetime, with axes
  $B\rho$ and $\Omega/B$.  The shaded region lies above the local
  light-cylinder curve, where $K=\partial_t+\Omega\partial_\phi$ is spacelike.
  The dashed horizontal line is the intrinsic threshold
  $\Omega_{\rm crit}/B=8/(3\sqrt3)$, and the dotted vertical line marks
  $B\rho_*=2/\sqrt3$.  Right: the corresponding diagram for a Minkowski
  cylinder of radius $L$.  In the cylinder the threshold is imposed by the
  wall and in Melvin spacetime it is generated by the asymptotic geometry.}
  \label{fig:phase}
\end{figure}

From the geometrical point of view, Melvin spacetime differs sharply from unbounded
Minkowski spacetime.  The function $\Omega_{\max}(\rho)$ giving the largest
angular velocity compatible with timelike circular motion at radius $\rho$ has
a global minimum,
\[
  \Omega_{\rm crit}=\frac{8B}{3\sqrt3},
\]
where $B$ is the magnetic field parameter.  Thus circularly rotating observers
with $\Omega<\Omega_{\rm crit}$ remain timelike at every radius.  For
$\Omega>\Omega_{\rm crit}$, timelike circular motion is possible only at radii
where $\Omega<\Omega_{\max}(\rho)$.  As Fig.~\ref{fig:phase} shows,
$\Omega_{\max}(\rho)$ diverges both on the axis and at radial infinity, in
contrast with the Minkowski case, where the corresponding bound tends to zero at
large radius.

The analytic core of the paper is that the same angular-velocity scale also controls the field
spectrum.  Since the radial equation depends on the azimuthal number only
through $m^2$, we label the nonaxisymmetric radial sectors by
$m=1,2,\ldots$; field modes with signed azimuthal numbers $\pm m$ share the
same radial eigenvalues $\radeig{m}{\radov}$.  We prove the strict bound on the
corresponding cutoff frequencies
\[
  \cutfreq{m}{\radov}>m\Omega_{\rm crit},
  \qquad m=1,2,\ldots,\quad \radov=0,1,2,\ldots.
\]
The stationary response derived below reduces the excitation rate to a sum over
channels.  For a positive-gap detector, the channel labelled by $m,\radov$
contributes to this rate only when
\[
  m\Omega-\frac{\omega_{\rm d}}{\gamma}\geq\cutfreq{m}{\radov},
\]
where $\gamma=dt/d\tau$ on the detector orbit.  Combining this condition with
the spectral bound, one finds that for
$0\leq\Omega\leq\Omega_{\rm crit}$ no positive-gap excitation channel remains
open.  The stationary excitation rate therefore vanishes, provided the chosen
circular orbit is timelike.  The critical value itself is included, with the
null circular orbit excluded.

Above the threshold, the large-$m$ asymptotics show that the result is sharp.
For fixed radial overtone and large positive $m$, the cutoff frequencies
satisfy
\[
  \cutfreq{m}{\radov}
  =
  m\Omega_{\rm crit}
  +
  B\left(\radov+\frac12\right)\frac{3\sqrt2}{4}
  +
  O(B/m).
\]
Thus even when $\Omega$ exceeds $\Omega_{\rm crit}$ by an arbitrarily small
positive amount, say $\Omega=\Omega_{\rm crit}+\delta$ with $\delta>0$, the
excess term $m\delta$ eventually exceeds both the detector gap contribution
$\omega_{\rm d}/\gamma$ and the finite $O(B)$ radial offset in the cutoff
frequency.  Hence, for every timelike circular detector orbit with
$\Omega_{\rm crit}<\Omega<\Omega_{\max}(\rho_0)$, sufficiently large
positive-$m$ channels contribute to the stationary excitation rate.  Very
close to the threshold the required $m$ can be very large, and if the detector is
far from the radial localization region of those modes the response can be
strongly suppressed.  The threshold is nevertheless sharp.

We also consider detectors coupled through a Gaussian switching profile with
characteristic proper-time width $T$.  The profile has noncompact temporal
support but decays rapidly outside this characteristic timescale.  We use the
terms \emph{finite-time} and \emph{finite-duration} in this effective sense.
The normalized finite-time response contains contributions that do not satisfy the
stationary frequency-matching condition, including the continuous $m=0$ sector,
and samples the channel-opening singularities of the stationary rate with finite
frequency width.

The paper is organized as follows.  Section~\ref{sec:geometry} derives the
geometric threshold for rigid rotation in Melvin spacetime.  Section~\ref{sec:qft}
constructs the scalar modes and the static vacuum.  Section~\ref{sec:response}
derives the detector response and the channel-opening condition.
Section~\ref{sec:no-click} proves the spectral bound, the no-click threshold and
the sharpness above threshold.  Section~\ref{sec:finite-response} discusses
finite-time responses.  Technical derivations and
numerical details are collected in the appendices.

\section{Rigid rotation in the Melvin spacetime}
\label{sec:geometry}

\subsection{The Melvin geometry}
\label{subsec:melvin-geometry}

We use the Bonnor--Melvin magnetic universe metric \cite{Bonnor1954,Melvin1965},
\begin{equation}
  \begin{aligned}
    ds^2={}&\Lambda(\rho)^2(-dt^2+d\rho^2+dz^2)
         +\frac{\rho^2}{\Lambda(\rho)^2}\,d\phi^2,\\
    \Lambda(\rho)={}&1+\frac{B^2\rho^2}{4}.
  \end{aligned}
  \label{eq:metric}
\end{equation}
Here $B>0$, $\phi\sim\phi+2\pi$, $\rho\geq0$, and
$t,z\in\mathbb R$.  The axis $\rho=0$ is regular: near the axis,
$\Lambda=1+O(\rho^2)$, and the $(\rho,\phi)$ part of the metric has the
usual polar form.  The spacetime is static and cylindrically symmetric, with
Killing fields $\partial_t$, $\partial_\phi$, and $\partial_z$.  Its
radial direction is noncompact, and there is no timelike boundary at which
scalar boundary data must be prescribed.  The static Killing field
$\partial_t$ is globally timelike, with
$g(\partial_t,\partial_t)=-\Lambda(\rho)^2<0$, so the static time coordinate provides the
natural positive-frequency notion used below to define the field vacuum.

The global causal structure is also simple.  Writing the metric in standard
static form, the optical spatial metric associated with the time coordinate
$t$ is
\begin{equation}
  h_{\rm opt}=d\rho^2+dz^2+\frac{\rho^2}{\Lambda(\rho)^4}\,d\phi^2.
  \label{eq:optical-metric}
\end{equation}
This metric is complete: the axis is regular, the $z$-direction is complete,
and the radial optical distance to $\rho=\infty$ is infinite.  By the standard
static criterion, completeness of the optical metric gives global hyperbolicity,
with the static-time slices as Cauchy hypersurfaces \cite{SanchezStatic2005}.
Garfinkle and Harris also identify Melvin spacetime as an explicit example in this static,
globally hyperbolic class and give the same conformal observer-space metric
\cite{GarfinkleHarris1997}.  Thus the hypersurfaces $t=\mathrm{const}$ are
boundaryless Cauchy surfaces, with the axis included as a regular interior
point.  In this sense Melvin spacetime supplies a globally hyperbolic background in which
any spectral confinement must come from the geometry itself, rather than from a
wall or from timelike-boundary data.

\subsection{Timelike circular orbits and the geometric threshold}
\label{subsec:geometric-threshold}

Rigid rotation with angular velocity $\Omega$ is generated by the helical
Killing field
\begin{equation}
  K=\partial_t+\Omega\,\partial_\phi.
  \label{eq:helical-killing}
\end{equation}
Its norm is
\begin{equation}
  g(K,K)=-\Lambda(\rho)^2
         +\Omega^2 \frac{\rho^2}{\Lambda(\rho)^2}.
  \label{eq:Knorm}
\end{equation}
The sign of $\Omega$ is immaterial for this geometric condition.  We take
$\Omega\geq0$; the opposite sense of rotation is recovered by
$m\to -m$ in the mode expansion.  A circular orbit at radius $\rho>0$ is
timelike precisely when
\begin{equation}
  0\leq \Omega<\Omega_{\max}(\rho),
  \qquad
  \Omega_{\max}(\rho)=\sqrt{\frac{-g_{tt}}{g_{\phi\phi}}}
             =\frac{\Lambda(\rho)^2}{\rho}.
  \label{eq:Omax}
\end{equation}
Equivalently,
\begin{equation}
  \Omega_{\max}(\rho)
  =\frac{1}{\rho}+\frac{B^2\rho}{2}+\frac{B^4\rho^3}{16}.
  \label{eq:Omax-expanded}
\end{equation}
Thus $\Omega_{\max}$ diverges both at the axis and at radial infinity.  It
has a single minimum, obtained from $d\Omega_{\max}/d\rho=0$, at
\begin{equation}
  \rho_* = \frac{2}{B\sqrt3},
  \qquad
  \Omega_{\rm crit}=\Omega_{\max}(\rho_*)=\frac{8B}{3\sqrt3}.
  \label{eq:critical}
\end{equation}
This angular velocity is the geometric rotation scale selected by the Melvin geometry.

For $0\leq\Omega<\Omega_{\rm crit}$, the helical Killing field is timelike
for every $\rho>0$, and the normalized co-rotating vector field
$K/\sqrt{-K^2}$ is globally defined.  At
$\Omega=\Omega_{\rm crit}$, the field $K$ is null on the single cylinder
$\rho=\rho_*$ and timelike elsewhere; a circular detector orbit at
$\rho_*=2/(B\sqrt3)$ is then null rather than timelike.  For
$\Omega>\Omega_{\rm crit}$, the equation
$\Omega=\Omega_{\max}(\rho)$ has two positive roots,
$\rho_-(\Omega)<\rho_+(\Omega)$, which coalesce at $\rho_*$ as
$\Omega\to\Omega_{\rm crit}$.  These roots are the Melvin speed-of-light
cylinders.  Between them, $\rho_-(\Omega)<\rho<\rho_+(\Omega)$, the helical
field is spacelike; outside this annular band it is timelike.  Thus, unlike in
unbounded Minkowski spacetime, the spacelike region is a finite annulus rather
than the exterior of a single light cylinder extending to infinity.

For a detector located at a fixed radius $\rho_0$, the local kinematic
requirement is simply
\begin{equation}
  0\leq\Omega<\Omega_{\max}(\rho_0).
  \label{eq:local-timelike-condition}
\end{equation}
This local condition should be kept distinct from the global scale
$\Omega_{\rm crit}$.  Below $\Omega_{\rm crit}$, it is automatically
satisfied for every $\rho_0>0$.  Above $\Omega_{\rm crit}$, it restricts the
allowed detector radii to the regions outside the spacelike annular band.  The
no-click theorem below combines this local timelike condition with a global
spectral bound.

Figure~\ref{fig:phase} displays the local timelike bound in Melvin spacetime and compares
it with the corresponding bound in a cylindrical Minkowski cavity.  In the
Minkowski cylinder, the no-click scale is imposed by the wall radius.  In
Melvin spacetime, the scale is intrinsic: it is the minimum of $\Omega_{\max}(\rho)$.

\section{Scalar field modes and the static vacuum}
\label{sec:qft}

Let $\Phi$ be a real massless minimally coupled scalar field obeying
\begin{equation}
  \Box \Phi=0.
  \label{eq:wave-equation}
\end{equation}
The global static Killing field $\partial_t$ defines the positive-frequency
splitting used throughout this paper.  For the metric~\eqref{eq:metric},
$\sqrt{-g}=\Lambda^2\rho$, and the wave equation takes the explicit form
\[
  \left[-\partial_t^2
  +\frac{1}{\rho}\partial_\rho\left(\rho\partial_\rho\right)
  +\partial_z^2
  +\frac{\Lambda^4}{\rho^2}\partial_\phi^2\right]\Phi=0.
\]
We separate variables as
\begin{equation}
  \Phi_{\omega k m}(x)
  =e^{-i\omega t}e^{ikz}e^{im\phi}R(\rho),
  \qquad m\in\mathbb Z,
  \label{eq:separation}
\end{equation}
where $k\in\mathbb R$ is the longitudinal momentum and $m$ is the signed
azimuthal quantum number, the eigenvalue of $-i\partial_\phi$.
The radial equation is
\begin{equation}
  R''+\frac{1}{\rho}R'
  +\left[\radpar-\frac{m^2\Lambda(\rho)^4}{\rho^2}\right]R=0,
  \qquad
  \radpar=\omega^2-k^2.
  \label{eq:radial}
\end{equation}
Equivalently, on $L^2((0,\infty),\rho\,d\rho)$,
\begin{equation}
  -\frac{1}{\rho}\frac{d}{d\rho}
  \left(\rho\frac{dR}{d\rho}\right)
  +m^2\Omega_{\max}(\rho)^2 R
  =\radpar R,
  \label{eq:SL}
\end{equation}
where we used
\begin{equation}
  \Omega_{\max}(\rho)^2
  =\frac{\Lambda(\rho)^4}{\rho^2}.
  \label{eq:potential-Omax}
\end{equation}
This identity is the first indication that the same geometric function that
controls the local light-cylinder condition also controls the transverse field
spectrum.

Regularity at the axis selects $R\sim \rho^{|m|}$.  At large radius, the
potential term in Eq.~\eqref{eq:SL} behaves as
\begin{equation}
  m^2\Omega_{\max}(\rho)^2
  \sim \frac{m^2B^8\rho^6}{256}.
  \label{eq:large-r-potential}
\end{equation}
Thus every nonzero azimuthal sector is radially confining.  No wall or
timelike-boundary data are introduced; the self-adjoint radial problem selects
normalizable decaying solutions because the asymptotic geometry makes the
potential unbounded.

Since the radial operator depends on the signed azimuthal number only through
$m^2$, the radial data are even under $m\to -m$.  We therefore use the
convention
\[
  R_{-m,\radov}(\rho)=R_{m\radov}(\rho),
  \qquad
  \cutfreqS{-m}{\radov}=\cutfreq{m}{\radov},
\]
whenever the discrete radial label $\radov$ is present.  The sign of $m$ is kept
in the field modes through the angular factor $e^{im\phi}$, and it is this
sign that enters the detector response.  The axisymmetric sector $m=0$ is its
own even sector, but its radial spectrum is continuous and will be treated
separately below.  For $m\neq0$, we denote the discrete radial eigenvalues by
$\radeig{m}{\radov}$, with $\cutfreq{m}{\radov}>0$.
Here $\radov=0,1,2,\ldots$ labels the radial overtones in order of increasing
eigenvalue, with $\radov=0$ denoting the radial ground state.  The positive quantities
$\cutfreq{m}{\radov}$ are the cutoff frequencies, and the full mode frequency is
\begin{equation}
  \omega_{m\radov}(k)=\sqrt{k^2+\radeig{m}{\radov}}.
  \label{eq:dispersion-discrete}
\end{equation}
Thus Melvin spacetime discretizes the nonaxisymmetric radial spectrum while leaving the
longitudinal momentum continuous.

The Klein-Gordon product on a $t=\mathrm{const}$ slice reduces to the radial
measure $\rho\,d\rho$ in the transverse problem.  We normalize the radial
functions by
\begin{equation}
  \int_0^\infty d\rho\,\rho\,
  R_{m\radov}(\rho)R_{m\radov'}(\rho)=\delta_{\radov\radov'},
  \qquad m\neq0.
  \label{eq:Rnorm-dimensional}
\end{equation}
The positive-frequency modes in the nonaxisymmetric sectors may then be written as
\begin{align}
  u_{m\radov k}(x)
  ={}&\frac{1}{2\pi}\frac{R_{m\radov}(\rho)}{\sqrt{2\omega_{m\radov}(k)}}
  \nonumber\\
  &\times e^{-i\omega_{m\radov}(k)t}e^{ikz}e^{im\phi},
  \qquad m\neq0.
  \label{eq:modes-discrete}
\end{align}
They obey
\begin{equation}
  (u_{m\radov k},u_{m'\radov'k'})
  =\delta_{mm'}\delta_{\radov\radov'}\delta(k-k').
  \label{eq:KG-discrete-normalization}
\end{equation}

The axisymmetric sector $m=0$ is different.  The confining term in
Eq.~\eqref{eq:SL} vanishes, and the transverse spectrum is continuous.  Writing
$\radpar=q^2$, with $q\geq0$, the regular radial functions are $J_0(q\rho)$
with
\begin{equation}
  \int_0^\infty d\rho\,\rho\,
  J_0(q\rho)J_0(q'\rho)=\frac{\delta(q-q')}{q}.
  \label{eq:bessel-normalization}
\end{equation}
A convenient set of positive-frequency modes is
\begin{align}
  u_{0qk}(x)
  ={}&\frac{1}{2\pi}\sqrt{\frac{q}{2\omega_{0q}(k)}}
  J_0(q\rho)
  \nonumber\\
  &\times e^{-i\omega_{0q}(k)t}e^{ikz},
  \qquad
  \omega_{0q}(k)=\sqrt{k^2+q^2}.
  \label{eq:m0-modes}
\end{align}
These modes satisfy
\begin{equation}
  (u_{0qk},u_{0q'k'})=\delta(q-q')\delta(k-k').
  \label{eq:KG-m0-normalization}
\end{equation}

The static Wightman function therefore splits naturally into a continuous
axisymmetric part and a discrete nonaxisymmetric part,
\begin{equation}
  G^+(x,x')=G^+_{0}(x,x')+G^+_{\rm disc}(x,x').
  \label{eq:Wightman-split}
\end{equation}
The discrete contribution is
\begin{align}
  G^+_{\rm disc}(x,x')
  ={}&\sum_{m\neq0}\sum_{\radov=0}^{\infty}\int_{-\infty}^{\infty} dk\,
  \frac{R_{m\radov}(\rho)R_{m\radov}(\rho')}{(2\pi)^2}
  \nonumber\\
  &\times\frac{e^{-i\omega_{m\radov}(k)(\Delta t-i\epsilon)}}{2\omega_{m\radov}(k)}
    e^{ik\Delta z+im\Delta\phi}.
  \label{eq:Wightman-disc}
\end{align}
The $m=0$ contribution is
\begin{align}
  G^+_{0}(x,x')
  ={}&\int_0^{\infty}dq\int_{-\infty}^{\infty}dk\,
  \frac{q\,J_0(q\rho)J_0(q\rho')}{(2\pi)^2}
  \nonumber\\
  &\times\frac{e^{-i\omega_{0q}(k)(\Delta t-i\epsilon)}}{2\omega_{0q}(k)}
    e^{ik\Delta z}.
  \label{eq:Wightman-m0}
\end{align}
As we will see, the axisymmetric continuum is absent from the stationary
excitation rate of a positive-gap rotating detector, but it is part of the field
theory and it reappears in finite-duration switched responses.

\section{Detector response}
\label{sec:response}

We now place a pointlike Unruh--DeWitt detector on a circular orbit at fixed
$(\rho,z)=(\rho_0,z_0)$.  The overall detector-field coupling is set to
unity, and we take $\Omega\geq0$.  The worldline is
\begin{align}
  t(\tau)&=\gamma\tau,
  &\phi(\tau)&=\gamma\Omega\tau,
  \nonumber\\
  \rho(\tau)&=\rho_0,
  &z(\tau)&=z_0,
  \label{eq:detector-worldline}
\end{align}
where $\tau$ is proper time and
\begin{equation}
  \gamma^{-2}
  =-K^2\big|_{\rho_0}
  =\Lambda_0^2-\frac{\Omega^2\rho_0^2}{\Lambda_0^2},
  \qquad
  \Lambda_0:=\Lambda(\rho_0).
  \label{eq:gamma}
\end{equation}
The orbit is timelike precisely when
\begin{equation}
  \Omega<\Omega_{\max}(\rho_0).
  \label{eq:local-constraint}
\end{equation}
Along the orbit, for $s=\tau-\tau'$,
\begin{equation}
  \Delta t=\gamma s,
  \qquad
  \Delta\phi=\gamma\Omega s,
  \qquad
  \Delta\rho=0,
  \qquad
  \Delta z=0.
  \label{eq:worldline-differences}
\end{equation}
The pullback of the static Wightman function is therefore stationary.  For each
nonaxisymmetric mode, the pullback to the detector orbit contains the helical
phase
\begin{equation}
  \exp\{-i\gamma[\omega_{m\radov}(k)-m\Omega]s\},
  \label{eq:helical-frequency-phase}
\end{equation}
where the sign of $m$ enters through the angular dependence of the field mode.
Thus the detector response is sensitive not only to the static frequency
$\omega_{m\radov}(k)$, but to the frequency with respect to the helical flow along
the orbit.

For a detector with energy gap $\omega_{\rm d}$, with $\omega_{\rm d}>0$
corresponding to excitation, the stationary transition rate is
\begin{equation}
  \dot{\mathcal F}(\omega_{\rm d})
  =\int_{-\infty}^{\infty} ds\,
  e^{-i\omega_{\rm d}s}G^+(s).
  \label{eq:stationary-rate-definition}
\end{equation}
For each nonaxisymmetric mode, the Fourier transform in
Eq.~\eqref{eq:stationary-rate-definition} enforces
$\omega_{\rm d}+\gamma[\omega_{m\radov}(k)-m\Omega]=0$.
A positive detector gap therefore requires a negative helical frequency.
Before performing the longitudinal integral, the nonaxisymmetric contribution can
be written as
\begin{align}
  \dot{\mathcal F}_{\rm disc}(\omega_{\rm d})
  ={}&\sum_{m\neq0}\sum_{\radov=0}^{\infty}\int_{-\infty}^{\infty} dk\,
  \frac{|R_{m\radov}(\rho_0)|^2}{(2\pi)^2\,2\omega_{m\radov}(k)}
  \nonumber\\
  &\times 2\pi\,
  \delta\!\left(\omega_{\rm d}
        +\gamma[\omega_{m\radov}(k)-m\Omega]\right).
  \label{eq:rate-before-k-integral}
\end{align}
For $\Omega\geq0$ and $\omega_{\rm d}>0$, only positive-$m$ sectors can
satisfy the delta-function constraint.  Define
\begin{equation}
  A_{m\radov}:=m\Omega-\frac{\omega_{\rm d}}{\gamma}
  -\cutfreq{m}{\radov}.
  \label{eq:channel-argument}
\end{equation}
The rate therefore reduces to
\begin{align}
  \dot{\mathcal F}(\omega_{\rm d})
  ={}&\frac{1}{2\pi\gamma}
  \sum_{m=1}^{\infty}\sum_{\radov=0}^{\infty}
  |R_{m\radov}(\rho_0)|^2
  \nonumber\\
  &\times
  \frac{\Theta(A_{m\radov})}{
  \sqrt{\left(m\Omega-\omega_{\rm d}/\gamma\right)^2-\radeig{m}{\radov}}}.
  \label{eq:rate-dimensional}
\end{align}

Each pair $(m,\radov)$ is a transverse waveguide channel.  It opens exactly when
\begin{equation}
  A_{m\radov}\geq0,
  \quad \hbox{or equivalently} \quad
  m\Omega
  \geq \cutfreq{m}{\radov}+\frac{\omega_{\rm d}}{\gamma}.
  \label{eq:channel-open}
\end{equation}
Equation~\eqref{eq:channel-open} is the bridge between the detector problem and
the spectral problem.  Stationary excitation is possible only if the rotational
shift $m\Omega$ exceeds both the redshifted detector gap and the transverse
cutoff frequency.  The square-root singularity of
Eq.~\eqref{eq:rate-dimensional} at a channel opening is the standard
one-dimensional density-of-states singularity associated with the continuous
longitudinal momentum; the same factor is obtained in the delta-function
reduction in Appendix~\ref{app:field-response}.

The axisymmetric $m=0$ sector is part of the static field decomposition, but
it is kinematically absent from the stationary excitation rate.  Pulling back
Eq.~\eqref{eq:Wightman-m0} gives the stationary delta function
\begin{equation}
  \delta\!\left(\omega_{\rm d}+\gamma\omega_{0q}(k)\right).
  \label{eq:m0-stationary-delta}
\end{equation}
For $\omega_{\rm d}>0$, this has no support because
$\omega_{0q}(k)>0$.  Consequently the $m=0$ sector is absent from
stationary excitation.  This absence is specific to positive-gap stationary
excitation: the same sector contributes to de-excitation and, as discussed in
Sec.~\ref{sec:finite-response}, to finite-duration switched responses.

The stationary rate is the ideal infinite-time limit.  A time-dependent
detector--field coupling is described by a smooth switching function
$\chi(\tau)$, with response
\begin{align}
  \mathcal F_\chi(\omega_{\rm d})
  ={}&\int_{-\infty}^{\infty}d\tau
    \int_{-\infty}^{\infty}d\tau'\,
  \chi(\tau)\chi(\tau')
  e^{-i\omega_{\rm d}(\tau-\tau')}
  \nonumber\\
  &\times G^+(x(\tau),x(\tau')).
  \label{eq:Fchi}
\end{align}
It is useful to divide this probability by the switching norm and define the
normalized finite-time response
\[
  R_\chi(\omega_{\rm d})
  :=\frac{\mathcal F_\chi(\omega_{\rm d})}{\|\chi\|_2^2},
  \qquad
  \|\chi\|_2^2:=\int_{-\infty}^{\infty}d\tau\,|\chi(\tau)|^2.
\]
Smooth switching replaces the exact stationary delta function by a finite-width
frequency kernel and gives a well-defined response function
\cite{Schlicht2004,LoukoSatz2006,Satz2007,LoukoSatz2008}.  In the
long-duration limit, $R_\chi$ reduces to the stationary rate away from exact
channel openings.  With switching, modes can contribute even when the frequency
mismatch $\Delta:=\omega_{\rm d}+\gamma(\omega-m\Omega)$ is nonzero;
all field modes continue to satisfy their dispersion relations.
In particular, the $m=0$ sector
contributes to Eq.~\eqref{eq:Fchi} even though it is absent from positive-gap
stationary excitation.  The explicit mode-sum formulas used below, including the
axisymmetric sector, are collected in Appendix~\ref{app:field-response}, and the
finite-time responses are discussed in Sec.~\ref{sec:finite-response}.

\section{Spectral confinement and the no-click threshold}
\label{sec:no-click}

The no-click result rests on a variational estimate for the nonaxisymmetric
radial operator.  In this section, unless otherwise stated,
$m=1,2,\ldots$ labels the nonaxisymmetric radial sectors.  For a normalizable
eigenfunction $R_{m\radov}$, define
\begin{equation}
  \|R_{m\radov}\|_\rho^2
  :=\int_0^\infty d\rho\,\rho\,|R_{m\radov}|^2.
  \label{eq:radial-norm}
\end{equation}
Equation~\eqref{eq:SL} gives the Rayleigh quotient
\begin{align}
  \radeig{m}{\radov}
  ={}&\frac{1}{\|R_{m\radov}\|_\rho^2}
  \Bigg[
  \int_0^\infty d\rho\,\rho\, |R'_{m\radov}|^2
  \nonumber\\
  &\qquad
  +m^2\int_0^\infty d\rho\,\rho\,
  \Omega_{\max}(\rho)^2 |R_{m\radov}|^2
  \Bigg].
  \label{eq:rayleigh}
\end{align}
Using $\Omega_{\max}(\rho)\geq\Omega_{\rm crit}$, and writing
$\Delta_\Omega(\rho):=\Omega_{\max}(\rho)^2-\Omega_{\rm crit}^2$, this implies
\begin{align}
  \radeig{m}{\radov}-m^2\Omega_{\rm crit}^2
  ={}&\frac{1}{\|R_{m\radov}\|_\rho^2}
  \int_0^\infty d\rho\,\rho\, |R'_{m\radov}|^2
  \nonumber\\
  &+\frac{m^2}{\|R_{m\radov}\|_\rho^2}
  \int_0^\infty d\rho\,\rho\,
  \Delta_\Omega(\rho)|R_{m\radov}|^2.
  \label{eq:rayleigh-gap}
\end{align}
Both terms on the right-hand side are non-negative, and they cannot both vanish
for a nonzero normalizable eigenfunction.  Vanishing of the first term would make
$R_{m\radov}$ constant almost everywhere, while vanishing of the second would
require support only at the isolated minimum $\rho=\rho_*$ of
$\Omega_{\max}$.  Neither possibility is compatible with a regular square-integrable
eigenfunction with radial measure $\rho\,d\rho$.  Taking the positive square
root gives the strict spectral bound
\begin{equation}
  \cutfreq{m}{\radov}>m\Omega_{\rm crit},
  \qquad m=1,2,\ldots,\quad \radov=0,1,2,\ldots.
  \label{eq:strict-gap-p}
\end{equation}
This is the spectral form of the
geometric threshold: at $\Omega=\Omega_{\rm crit}$, the lowest allowed static
frequency in every nonaxisymmetric sector still lies above the corresponding
helical shift $m\Omega$.

We now combine the spectral bound with the stationary response formula.  We
state the result for $\Omega\geq0$; the opposite orientation follows by
reversing the sign of the azimuthal modes.  Consider a uniformly rotating
detector with positive energy gap $\omega_{\rm d}>0$, on a circular orbit at
radius $0<\rho_0<\infty$, coupled to the static vacuum of the massless
minimally coupled scalar field in Melvin spacetime.  If
\begin{equation}
  0\leq\Omega\leq\Omega_{\rm crit},
  \qquad
  \Omega<\Omega_{\max}(\rho_0),
  \label{eq:no-click-hypotheses}
\end{equation}
then the stationary excitation rate vanishes:
\begin{equation}
  \dot{\mathcal F}(\omega_{\rm d})=0.
  \label{eq:no-click}
\end{equation}
Indeed, for $\Omega\geq0$ and $\omega_{\rm d}>0$, stationary excitation can
only come from sectors with $m\geq1$.  For such sectors, the opening condition
is Eq.~\eqref{eq:channel-open}.  Under the hypotheses
$0\leq\Omega\leq\Omega_{\rm crit}$, however, the positive detector gap and the
strict spectral bound imply
\begin{equation}
  m\Omega-\frac{\omega_{\rm d}}{\gamma}
  < m\Omega
  \leq m\Omega_{\rm crit}
  < \cutfreq{m}{\radov}.
  \label{eq:no-click-chain}
\end{equation}
It follows from equation~\eqref{eq:no-click-chain} that the opening
condition~\eqref{eq:channel-open} cannot be satisfied for any
positive $m$.  The $m=0$ sector was already excluded from positive-gap stationary
excitation in Sec.~\ref{sec:response}, and negative-$m$ sectors cannot satisfy
the channel condition for $\Omega\geq0$ either.  Equation~\eqref{eq:no-click}
follows.

For $\Omega<\Omega_{\rm crit}$, the helical Killing field is timelike
everywhere, so the local condition in Eq.~\eqref{eq:no-click-hypotheses} is
automatic for every $\rho_0>0$.  The critical case is different.  At
$\Omega=\Omega_{\rm crit}$, $K$ is null on the cylinder $\rho=\rho_*$, and
a detector placed on that cylinder would follow a null orbit.  This is why the
local condition excludes $\rho_0=\rho_*$.  For every allowed orbit at
criticality, however, the no-click result remains valid because the spectral
inequality is strict.

\subsection{Sharpness above threshold}
\label{subsec:sharpness}

The threshold $\Omega_{\rm crit}$ is sharp.  Near the minimum of
$\Omega_{\max}$,
\begin{equation}
  \Omega_{\max}(\rho)^2
  =\Omega_{\rm crit}^2
  +\frac{8}{3}B^4(\rho-\rho_*)^2
  +O\!\left(B^5|\rho-\rho_*|^3\right).
  \label{eq:Omax-harmonic-expansion}
\end{equation}
For fixed radial overtone and large positive $m$, the radial problem is
therefore a harmonic oscillator about $\rho_*$, to leading order.  The
corresponding cutoff frequencies have the asymptotic form
\begin{equation}
  \cutfreq{m}{\radov}
  =m\Omega_{\rm crit}
  +B\left(\radov+\frac12\right)\frac{3\sqrt2}{4}
  +O(B/m).
  \label{eq:large-m-spectrum}
\end{equation}
The corresponding eigenfunctions are localized near $\rho_*$ with radial
width of order $B^{-1}m^{-1/2}$.

Now fix a detector radius $0<\rho_0<\infty$ and choose an angular velocity in
the timelike interval
\begin{equation}
  \Omega_{\rm crit}<\Omega<\Omega_{\max}(\rho_0).
  \label{eq:sharpness-interval}
\end{equation}
For the fundamental radial channel $\radov=0$, Eq.~\eqref{eq:large-m-spectrum}
turns the opening condition into
\begin{align}
  &0< m\Omega-\frac{\omega_{\rm d}}{\gamma}-\cutfreq{m}{0}
  \nonumber\\
  &\quad
  = m(\Omega-\Omega_{\rm crit})
    -\frac{\omega_{\rm d}}{\gamma}
    -\frac{3B\sqrt2}{8}
    +O(B/m).
  \label{eq:large-m-opening}
\end{align}
The right-hand side is positive for all sufficiently large $m$.  In
particular, the first open channel close to threshold scales as
\begin{equation}
  m_{\rm open}
  \sim
  \frac{\omega_{\rm d}/\gamma+3B\sqrt2/8}
       {\Omega-\Omega_{\rm crit}}
  \qquad
  (\Omega\to\Omega_{\rm crit}^{+}).
  \label{eq:m-open-scaling}
\end{equation}
The fundamental radial eigenfunction, corresponding to $n=0$, has no nodes on
$(0,\infty)$, so its value is nonzero at any detector radius
$0<\rho_0<\infty$.  Therefore, by Eq.~\eqref{eq:rate-dimensional}, whenever
this fundamental channel is open it gives a nonvanishing contribution to the
stationary excitation rate.  Thus the threshold is sharp.

Very close to the threshold, however, the required $m$ can be very large, and when
the detector is far from the localization region around $\rho_*$ the response
can be strongly suppressed.  This distinction between channel opening and
response size is visible in Fig.~\ref{fig:stationary-switched-overlay}, where
the stationary response shows the successive channel-opening singularities above
the threshold.

\subsection{Interpretation of the threshold}
\label{subsec:threshold-interpretation}

The no-click result combines a local kinematic condition with a global spectral
threshold.  The condition $\Omega<\Omega_{\max}(\rho_0)$ says that the chosen
circular orbit is timelike.  The angular velocity $\Omega_{\rm crit}$ is the
minimum of the same light-cylinder function over the entire radial geometry, and
it controls the cutoff frequency in every nonaxisymmetric sector.  Below this
global threshold, no positive-gap stationary excitation channel can make
$m\Omega-\omega_{\rm d}/\gamma$ exceed the corresponding cutoff frequency.
Above it, timelike circular orbits still exist, but a chosen detector orbit
must satisfy $\Omega<\Omega_{\max}(\rho_0)$.  For such orbits, the large-$m$
modes open channels whenever Eq.~\eqref{eq:sharpness-interval} is satisfied.

Melvin spacetime realizes the Davies--Dray--Manogue mechanism without a wall
\cite{DaviesDrayManogue1996}.  Davies--Dray--Manogue already exhibited wall-free
cases, including $S^2\times\mathbb{R}^2$ and the Einstein static universe,
and Nicolaevici's general no-response result captures the same spectral logic
under compact confinement assumptions \cite{Nicolaevici2001}.  The distinctive
feature here is the combination of global hyperbolicity, absence of a timelike
boundary, radial noncompactness, and asymptotic geometric confinement for
$m\neq0$.  The axisymmetric sector remains continuous, but it cannot contribute
to the stationary excitation rate for $\omega_{\rm d}>0$.  It reappears for
finite-duration switching and related nonstationary observables.

Comparisons with anti-de Sitter spacetime and with rotating-state constructions
are useful but limited.  In AdS, scalar dynamics depends on boundary conditions,
or equivalently on a choice of self-adjoint extension at a timelike conformal
boundary \cite{AvisIshamStorey1978,IshibashiWald2004}, and rotating vacua and
thermal states have their own global speed-of-light-surface structure
\cite{KentWinstanley2015,ThompsonWinstanley2025}.  In flat or asymptotically
flat settings, speed-of-light surfaces similarly obstruct global rotating
equilibrium constructions without further restrictions
\cite{DeLorenciSvaiter1999,DuffyOttewill2003,AmbrusWinstanley2014,AmbrusWinstanley2021}.
Melvin spacetime has no timelike boundary.  The state used here is the static vacuum on a
globally hyperbolic spacetime, and the observable is the response of a detector
on one timelike circular orbit.

\section{Finite-time response}
\label{sec:finite-response}

\begin{figure}[!htbp]
  \centering
  \includegraphics[width=0.98\textwidth]{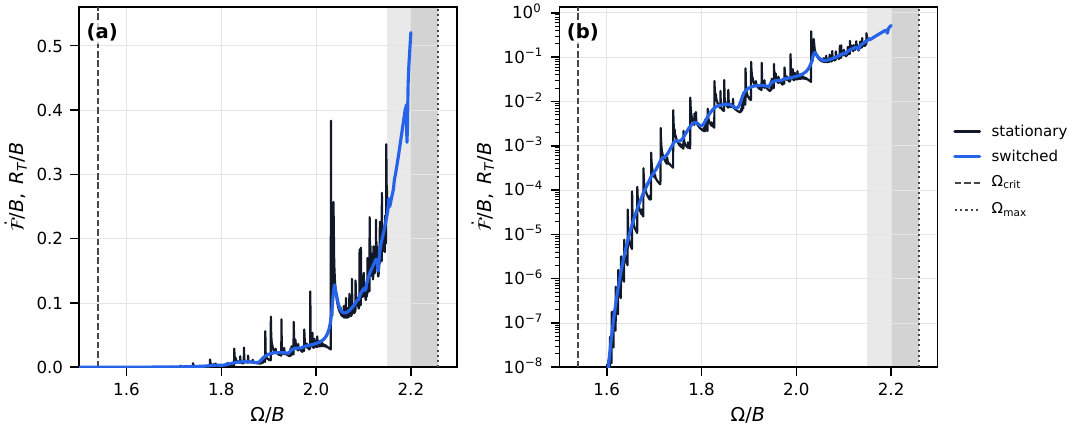}
  \caption{Stationary and finite-time responses for
  $B\rho_0=0.5$ and $\omega_{\rm d}/B=1$, shown on a linear scale in panel (a)
  and on a logarithmic scale in panel (b).  The black curve is the unsmoothed
  stationary rate $\dot{\mathcal F}/B$; the blue curve is the normalized
  Gaussian-switched response $R_T/B=\mathcal F_T/(B\|\chi_T\|_2^2)$ for
  $BT=8$.  Vertical lines mark $\Omega_{\rm crit}=8B/(3\sqrt3)$ and the local
  bound $\Omega_{\max}(\rho_0)$.  The stationary spikes are the square-root
  channel-opening singularities of the ideal rate; Gaussian switching samples the
  same channel structure with finite frequency width.  The shaded bands mark the
  approach to the local bound, where high-overtone channels make direct
  summation increasingly sensitive.  The curves are shown only over ranges
  stable under direct summation; in the lighter band only $R_T$ is displayed.}
  \label{fig:stationary-switched-overlay}
\end{figure}

The stationary rate is the ideal infinite-time response.
The finite-time response $R_\chi$ was introduced
in Sec.~\ref{sec:response}; here we use the Gaussian profile
$\chi_T(\tau)=\exp[-\tau^2/(2T^2)]$, for which
$\|\chi_T\|_2^2=\sqrt\pi\,T$, and write $R_T=R_{\chi_T}$.  The complete
mode-sum formulas, including the continuous $m=0$ sector, are collected in
Appendix~\ref{app:field-response}; the radial spectral calculation used in the
mode sums is summarized in Appendix~\ref{app:spectral-numerics}.

Figure~\ref{fig:stationary-switched-overlay} compares the stationary channel
rate with $R_T$ as functions of $\Omega$.  The linear panel gives the
absolute scale of the response.  The logarithmic panel resolves the successive
channel openings above $\Omega_{\rm crit}$: the serrated structure of the
black curve is the sequence of square-root density-of-states singularities that
arise from the continuous longitudinal momentum.  The Gaussian-switched response
samples the same channel structure with finite frequency width and is therefore
smooth on the scale of individual openings.

Below the threshold the stationary rate vanishes exactly.  The finite-time
response need not vanish at finite $T$, because the switching kernel allows
contributions that do not satisfy the stationary frequency-matching condition;
for $BT=8$ and the parameters shown, the below-threshold signal lies below the
displayed scale.  The Gaussian-switched curve includes all sectors present with
switching, including the
axisymmetric $m=0$ sector.  For the parameters of the figure this contribution
is below the global scale, but it is part of $R_T$ and is absent only from the
positive-gap stationary excitation rate.

The shaded bands indicate the approach to the local bound
$\Omega_{\max}(\rho_0)$.  In this region high-overtone channels make direct
mode sums increasingly sensitive, so the plotted curves are restricted to the
ranges where the direct summation is stable: for the parameters of
Fig.~\ref{fig:stationary-switched-overlay}, the stationary curve is displayed up
to $\Omega/B=2.15$, while the Gaussian-switched curve is displayed up to
$\Omega/B=2.20$.  The analytic no-click threshold itself follows from the
spectral bound proved in Sec.~\ref{sec:no-click}.

\section{Conclusions}
\label{sec:conclusions}

We have shown that the Melvin magnetic universe realizes the confined
rotating-detector mechanism without a reflecting wall, compact radial topology,
or boundary data at a timelike boundary.  The spacetime is globally hyperbolic
and radially noncompact, but its asymptotic geometry confines nonaxisymmetric
scalar modes in the radial direction while leaving the longitudinal momentum
continuous.  In this sense Melvin spacetime acts as a geometrical waveguide rather than a
box.

The geometric scale selected by rigid rotation is the minimum of the local
angular-velocity bound for timelike circular motion,
\[
  \Omega_{\rm crit}
  =\min_{\rho>0}\Omega_{\max}(\rho)
  =\frac{8B}{3\sqrt3}.
\]
The same scale controls the radial spectrum.  For the nonaxisymmetric radial
sectors labelled by $m=1,2,\ldots$, a Rayleigh-quotient estimate gives
\[
  \cutfreq{m}{\radov}>m\Omega_{\rm crit},
  \qquad m=1,2,\ldots,\quad \radov=0,1,2,\ldots.
\]
Together with the detector channel condition, this excludes every stationary
positive-gap excitation channel whenever
\[
  0\leq\Omega\leq\Omega_{\rm crit},
  \qquad
  \Omega<\Omega_{\max}(\rho_0).
\]
The first inequality is the global spectral threshold; the second is the local
condition that the chosen circular detector orbit be timelike.  The critical
angular velocity is included, with the null circular orbit at
$\rho=2/(B\sqrt3)$ excluded.

The threshold is sharp.  At fixed radial overtone and large positive $m$,
\[
  \cutfreq{m}{\radov}
  =m\Omega_{\rm crit}
  +B\left(\radov+\frac12\right)\frac{3\sqrt2}{4}
  +O(B/m),
\]
so channels open for every timelike circular orbit with
$\Omega_{\rm crit}<\Omega<\Omega_{\max}(\rho_0)$, for sufficiently large
$m$.  Close to the threshold the required azimuthal number can be very large,
and the relevant radial modes can be strongly suppressed at the detector
position.  Thus the response just above the threshold can be strongly
suppressed, even though it is not identically zero.

Finite-duration operation probes a related but distinct observable.  The
normalized Gaussian-switched response samples the same Wightman function with
characteristic proper-time width $T$ and resolves the ideal stationary channel
structure with a finite frequency width.  It also contains contributions, including the
axisymmetric $m=0$ continuum, that are absent from the positive-gap stationary
excitation rate.  The numerical responses shown above illustrate these features
without entering the endpoint region where the local kinematic bound makes
direct mode sums increasingly sensitive to high-overtone channels.

The same angular velocity $8B/(3\sqrt3)$ therefore appears in three connected
roles: as the minimum of the Melvin light-cylinder function, as the large-$m$
slope of the radial cutoff frequencies, and as the sharp threshold for
stationary detector excitation.  This identifies Melvin spacetime as a boundaryless,
globally hyperbolic, geometrical-waveguide realization of the rotating-detector
no-click mechanism.

\section*{Data availability statement}

No new observational or experimental data were generated in this work.  The
numerical data underlying the figures are available from the authors
upon reasonable request.

\ack{
R.A.M. was partially supported by Conselho Nacional de Desenvolvimento
Cient\'ifico e Tecnol\'ogico (CNPq, Brazil) under Grant No.~316780/2023-5 and by
Funda\c{c}\~ao de Amparo \`a Pesquisa do Estado de S\~ao Paulo (FAPESP) under
Grant No.~2024/00923-6.
J.P.M.P. acknowledges partial support from Conselho Nacional de Desenvolvimento
Cient\'ifico e Tecnol\'ogico (CNPq, Brazil) under Grant No.~305194/2025-9 and by
Funda\c{c}\~ao de Amparo \`a Pesquisa do Estado de S\~ao Paulo (FAPESP) under
Grant No.~2024/00923-6.
The authors used OpenAI ChatGPT (GPT-5.5) and OpenAI Codex tools as interactive
aids for exploratory discussion, editing, LaTeX preparation, and auxiliary
code/plot checks.  The authors remain fully responsible for this work.
}

\appendix
\counterwithin*{equation}{section}
\renewcommand{\theequation}{\thesection\arabic{equation}}
\renewcommand{\theHequation}{\thesection.\arabic{equation}}

\section{Detector response formulas}
\label{app:field-response}

This appendix collects the mode-sum formulas used in the stationary and
finite-time detector responses.  We use the mode normalization of
Sec.~\ref{sec:qft} and the detector trajectory of Sec.~\ref{sec:response}.

\subsection{Stationary delta-function reduction}
\label{app:stationary-reduction}

For the nonaxisymmetric contribution in Eq.~\eqref{eq:rate-before-k-integral},
set
\begin{equation}
  b_{m\radov}:=m\Omega-\frac{\omega_{\rm d}}{\gamma}.
\end{equation}
For $\Omega\geq0$ and $\omega_{\rm d}>0$, only $m>0$ can give support to
the excitation delta function.  The longitudinal integral is nonzero only when
$b_{m\radov}\geq\cutfreq{m}{\radov}$.  Using the two roots
$k=\pm\sqrt{b_{m\radov}^2-\radeig{m}{\radov}}$ and
$d\omega_{m\radov}/dk=k/\omega_{m\radov}$, one obtains
\begin{align}
  &\int_{-\infty}^{\infty} dk\,
    \frac{1}{2\omega_{m\radov}(k)}
    \delta\!\left(\omega_{\rm d}+\gamma[\omega_{m\radov}(k)-m\Omega]\right)
    \nonumber\\
  &\qquad
    =\frac{1}{\gamma}
    \frac{\Theta\!\left(b_{m\radov}-\cutfreq{m}{\radov}\right)}
         {\sqrt{b_{m\radov}^2-\radeig{m}{\radov}}}.
\end{align}
Together with the factor $2\pi/(2\pi)^2$ in
Eq.~\eqref{eq:rate-before-k-integral}, this gives Eq.~\eqref{eq:rate-dimensional}.
The square-root factor is the one-dimensional density-of-states singularity
associated with the continuous longitudinal momentum.  The stationary
axisymmetric contribution contains
$\delta(\omega_{\rm d}+\gamma\omega_{0q}(k))$, which has no support for
$\omega_{\rm d}>0$; hence the continuous $m=0$ sector is absent from
stationary excitation with positive gap.

\subsection{Finite-duration switching}
\label{app:finite-switching}

For a smooth switching function, each mode contributes the squared Fourier
amplitude of the switching profile at the corresponding detector frequency.
With the normalized response $R_\chi=\mathcal F_\chi/\|\chi\|_2^2$, define
\begin{equation}
  K_\chi(a):=\frac{|\widetilde\chi(a)|^2}{\|\chi\|_2^2},
  \qquad
  \widetilde\chi(a)=\int_{-\infty}^{\infty}d\tau\,e^{-ia\tau}\chi(\tau).
  \label{eq:switching-kernel-general}
\end{equation}
Finite switching replaces the stationary factor $2\pi\delta(a)$ by the
positive kernel $K_\chi(a)$.  The nonaxisymmetric sectors give
\begin{align}
  R_{\chi,\rm disc}
  ={}&\sum_{m\neq0}\sum_{\radov=0}^{\infty}\int_{-\infty}^{\infty} dk\,
  \frac{|R_{m\radov}(\rho_0)|^2}{(2\pi)^2\,2\omega_{m\radov}(k)}
  \nonumber\\
  &\times
  K_\chi\!\left(\omega_{\rm d}
        +\gamma[\omega_{m\radov}(k)-m\Omega]\right),
  \label{eq:Rchi-disc-general}
\end{align}
where the even-in-$m$ convention for the radial data is understood.  The
axisymmetric sector gives
\begin{align}
  R_{\chi,0}
  ={}&\int_0^\infty dq\int_{-\infty}^{\infty} dk\,
  \frac{qJ_0(q\rho_0)^2}{(2\pi)^2\,2\omega_{0q}(k)}
  \nonumber\\
  &\times
  K_\chi\!\left(\omega_{\rm d}+\gamma\omega_{0q}(k)\right).
  \label{eq:Rchi-m0-general}
\end{align}

For the Gaussian profile used in Sec.~\ref{sec:finite-response},
\begin{equation}
  \chi_T(\tau)=\exp\!\left(-\frac{\tau^2}{2T^2}\right),
  \qquad
  \|\chi_T\|_2^2=\sqrt\pi\,T,
  \label{eq:gaussian-switch}
\end{equation}
the normalized kernel is
\begin{align}
  K_T(a)&=2\sqrt\pi\,T\,e^{-T^2a^2},
  \nonumber\\
  K_T(a)&\longrightarrow 2\pi\delta(a)
  \qquad \text{as }T\to\infty
  \label{eq:gaussian-kernel}
\end{align}
in the sense of distributions.  For the axisymmetric contribution one may set
$k=s\cos\theta$, $q=s\sin\theta$, with $0\leq\theta\leq\pi$.  This gives
\begin{align}
  R_{T,0}
  ={}&\frac{1}{(2\pi)^2}\int_0^\infty ds\,\frac{s}{2}
  K_T(\omega_{\rm d}+\gamma s)
  \nonumber\\
  &\times\int_0^\pi d\theta\,\sin\theta\,
  J_0(s\rho_0\sin\theta)^2.
  \label{eq:gaussian-m0-polar}
\end{align}
This form is useful for evaluating the continuous $m=0$ contribution to the
finite-time response.

In Fig.~\ref{fig:stationary-switched-overlay}, the stationary curve is displayed
up to $\Omega/B=2.15$, and the Gaussian-switched curve up to
$\Omega/B=2.20$, where increasing the summation cutoffs changes the curves below
the visual resolution of the figure.  No terminal semiclassical continuation is
included in the plotted data.  The Gaussian-switched curve was evaluated
directly from Eqs.~\eqref{eq:Rchi-disc-general} and
\eqref{eq:Rchi-m0-general}.  For each nonaxisymmetric mode the integrand is even
in the longitudinal momentum, and the $k$-integral was truncated only where the
Gaussian kernel was exponentially small.  The sums over azimuthal number and
radial overtone were enlarged until the plotted curve was stable at the visible
resolution.  The axisymmetric contribution was evaluated using
Eq.~\eqref{eq:gaussian-m0-polar}.  The radial eigenvalues and profiles entering the
nonaxisymmetric sums are those described in
Appendix~\ref{app:spectral-numerics}.

\section{Spectral asymptotics and numerical spectrum}
\label{app:spectral-numerics}

\subsection{Large-\texorpdfstring{$m$}{m} expansion}
\label{app:large-m-expansion}

This subsection records the local large-$m$ estimate used in
Sec.~\ref{subsec:sharpness}.  Passing from $R$ to $u=\sqrt{\rho}\,R$
puts the radial equation in Schr\"odinger form,
\begin{equation}
  -u''+\left[m^2\Omega_{\max}(\rho)^2-\frac{1}{4\rho^2}\right]u
  =\radpar u.
  \label{eq:app-schrodinger-radial}
\end{equation}
The term $-1/(4\rho^2)$ affects $\radpar$ only at order $B^2$ for the
large-$m$, fixed-overtone expansion and therefore does not change the
$O(mB^2)$ oscillator correction.  Expanding the geometric potential around
$\rho_*=2/(B\sqrt3)$,
\begin{equation}
  \Omega_{\max}(\rho)^2
  =\Omega_{\rm crit}^2
    +\frac{8}{3}B^4(\rho-\rho_*)^2
    +O\!\left(B^5|\rho-\rho_*|^3\right),
\end{equation}
one obtains, to leading order with $x=\rho-\rho_*$,
\begin{equation}
  \left[-\frac{d^2}{dx^2}
  +\frac{8}{3}m^2B^4x^2\right]u
  =\left(\radpar-m^2\Omega_{\rm crit}^2\right)u.
  \label{eq:app-local-oscillator}
\end{equation}
This is the oscillator $-d^2/dx^2+\beta^2x^2$, with
$\beta=mB^2\sqrt{8/3}$.  Its eigenvalue shifts are $(2j+1)\beta$,
$j=0,1,2,\ldots$.  Identifying this local oscillator overtone with the
radial overtone $\radov$,
\begin{equation}
  \radeig{m}{\radov}
  =m^2\Omega_{\rm crit}^2
  +(2\radov+1)mB^2\sqrt{\frac83}
  +O(B^2).
  \label{eq:app-large-m-radeig}
\end{equation}
Taking the square root gives
\begin{equation}
  \cutfreq{m}{\radov}
  =m\Omega_{\rm crit}
  +B\left(\radov+\frac12\right)\frac{3\sqrt2}{4}
  +O(B/m),
\end{equation}
which is Eq.~\eqref{eq:large-m-spectrum}.  The same local oscillator has width
$\beta^{-1/2}=O(B^{-1}m^{-1/2})$, giving the localization scale quoted in
Sec.~\ref{subsec:sharpness}.

\subsection{Numerical spectrum}
\label{app:numerical-spectrum}

The radial eigenvalues used in the mode sums were obtained from the
self-adjoint Sturm--Liouville problem in Eq.~\eqref{eq:SL}, using the radial
measure $\rho\,d\rho$.  Numerically we measured radii in units of $B^{-1}$
and frequencies in units of $B$, equivalently setting $B=1$ and restoring
dimensions at the end.  For each nonaxisymmetric radial sector
$m=1,2,\ldots$, the half-line
was truncated to $0\leq\rho\leq\rho_{\max}$.  At the axis we imposed the regular
Frobenius branch,
\begin{equation}
  R(\rho)\propto \rho^m\qquad (\rho\to0),
  \label{eq:app-frobenius-axis}
\end{equation}
and at large radius the normalizable decaying branch selected by the Melvin
potential.  The outer endpoint and the radial resolution were varied until the
cutoff frequencies used in the plotted mode sums were stable at the displayed
scale.

As an independent check, the same cutoff frequencies were compared with the scalar
normal-mode frequencies of Brito, Cardoso and Pani
\cite{BritoCardosoPani2014}.  At $k=0$ the normal-mode frequency equals the
cutoff frequency, $\omega=\cutfreq{m}{\radov}$.  This comparison checks the
normalization and radial-overtone labelling used in the detector calculation.

\end{document}